\documentclass[journal]{IEEEtran}

\usepackage{cite}
\usepackage{amsmath,amssymb,amsfonts}
\usepackage{graphicx}
\usepackage{xcolor}
\usepackage[hidelinks]{hyperref}
\begin{document}

\title{Graph-Based Pair Selection for SBAS InSAR Time Series}

\author{Bertrand~Rouet-Leduc and Claudia~Hulbert%
\thanks{B.R.L. acknowledges funding from JSPS and the Hakubi program. B.R.L. and C.H. acknowledge funding from the U.S. AFTAC's MINEM program (FA9453-21-9-0054). (Corresponding author: Claudia Hulbert.)}%
\thanks{B. Rouet-Leduc and C. Hulbert contributed equally to this work.}%
\thanks{B. Rouet-Leduc is with the Disaster Prevention Research Institute, Kyoto University, Kyoto, Japan.}%
\thanks{C. Hulbert is with Geolabe, Los Alamos, NM, USA (e-mail: claudia@geolabe.com).}}


\maketitle

\begin{abstract}
Interferometric synthetic aperture radar (InSAR) measures ground deformation with millimeter precision, but turning image archives into deformation time series is limited mainly by processing cost: every interferogram must be formed, filtered, and unwrapped, and a 150-image archive already contains over 11\,000 candidate pairs.
Choosing which pairs to process is thus a key step of small baseline subset (SBAS) analysis.
Existing strategies rely on simple geometric rules, such as a maximum time separation between images, or discard pairs of low expected quality.
Pair quality, measured by interferometric coherence, can be predicted before any interferogram is formed, but we show that simply keeping the pairs with the highest predicted coherence fails: these pairs are concentrated at short time separations and leave many acquisition dates disconnected.
We instead treat pair selection as a network design problem.
We first build the network of highest total predicted coherence that connects all dates, a maximum spanning tree, and then add high-coherence pairs so that every date is covered by several interferograms.
We compare it with the main strategies of the literature on a benchmark that embeds synthetic deformation in real Sentinel-1 data from Colorado.
When only a small number of interferograms can be processed, the proposed selection reduces displacement errors by about 30~mm with respect to the classical methods and remains competitive at larger budgets, and a fully synthetic benchmark confirms the benefit of this network-design approach.
With pair quality predictable in advance, the key to efficient pair selection is the structure of the network.
\end{abstract}

\begin{IEEEkeywords}
Interferometric synthetic aperture radar (InSAR), small baseline subset (SBAS), time series, interferogram network, pair selection, coherence, maximum spanning tree, Sentinel-1.
\end{IEEEkeywords}

\section{Introduction}
\label{sec:intro}

\IEEEPARstart{G}{round} deformation monitoring using Interferometric Synthetic Aperture Radar (InSAR) has become a cornerstone of geodesy and natural-hazard assessment~\cite{Massonnet1998,Burgmann2000,Biggs2020}.
By measuring the phase difference between two radar images of the same area, InSAR maps surface displacement with millimeter-to-centimeter precision over areas of hundreds of kilometers, day and night and through clouds.
It is used to study earthquakes and interseismic strain accumulation~\cite{Jolivet2012}, volcanic unrest~\cite{Biggs2014}, and anthropogenic subsidence~\cite{Galloway2011}, and increasingly to monitor landslides, mining, groundwater extraction and infrastructure.
The Sentinel-1 constellation acquires images every 6 to 12~days over most land surfaces, generating archives of hundreds of acquisitions per region, and exploiting these dense archives through time-series analysis is essential for resolving slow deformation processes.
As archives keep growing and InSAR moves towards systematic, continental-scale and near-real-time monitoring, the computing cost of time-series processing, rather than data availability, is becoming the main bottleneck, and reducing it broadens the range of applications that InSAR can serve.

The first step in any such analysis is deciding which pairs of acquisitions to combine into interferograms.
Forming an interferogram is costly: the two images have to be co-registered and resampled, multiplied pixel by pixel, multilooked and filtered, and the resulting wrapped phase has to be unwrapped.
Phase unwrapping is a computationally demanding and error-prone step~\cite{Goldstein1988,Chen2001}, and its cost and failure rate increase as the interferogram becomes noisier.
The total processing cost therefore grows linearly with the number of interferograms, and the number of possible pairs grows quadratically with the number of images: a 150-image archive contains over 11,000 candidate pairs, yet forming more than a few hundred interferograms is computationally impractical in operational pipelines.
The choice of pairs also directly controls both the noise level of the resulting time series and the dates that can be recovered.
If the quality of each pair could be estimated \emph{before} forming its interferogram, all candidate pairs could be screened at negligible cost and the processing budget spent only on the pairs that are worth it.

Existing pair-selection strategies rely largely on geometric proxies for pair quality.
Berardino et al.~\cite{Berardino2002} introduced the Small Baseline Subset (SBAS) approach, which combines interferograms formed from pairs with a small orbital separation (perpendicular baseline) to limit spatial decorrelation; in practice, SBAS networks are commonly also bounded by a maximum time separation (temporal baseline).
Pepe and Lanari~\cite{Pepe2006} processed interferograms forming a Delaunay triangulation of the acquisitions in the (time, perpendicular baseline) plane, which links each acquisition to its nearest neighbors and yields a connected network with few pairs; Lee and Shirzaei~\cite{Lee2023} later combined the Delaunay triangulation with a dyadic downsampling of the acquisitions (dyadic Delaunay), so that the network also contains pairs with progressively longer time separations.
A further heuristic combines a dense tier of short-baseline pairs with a sparser tier of long-baseline pairs (two-tier network).
A separate line of work uses interferometric coherence as a per-pair quality criterion~\cite{Wu2019coh,Wang2022coh,Zhang2023coh,Smittarello2022}, but typically as a threshold or filter on top of a baseline-based selection rather than as a continuous weight in combination with a structural connectivity constraint.
Smittarello et al.~\cite{Smittarello2022}, for instance, narrow the classical baseline-based selection with a coherence proxy and use graph-theory methods to balance the use of each image, reducing the number of interferograms by up to $75\%$.
Spanning trees and other graph constructions have also been applied to interferogram networks: Refice et al.~\cite{Refice2006} built minimum spanning trees on an a priori model of interferometric quality; Perissin and Wang~\cite{Perissin2012} built a spanning tree maximizing the modeled coherence of its links and suggested adding the most coherent remaining links to it; the MintPy software keeps the maximum-coherence spanning tree when discarding low-coherence interferograms~\cite{Yunjun2019}; Youm et al.~\cite{Youm2020} built a spanning tree on coherence predicted from spatial and temporal baselines; Pepe et al.~\cite{Pepe2015} selected interferograms by simulated annealing to maximize their average coherence; and Duan et al.~\cite{Duan2020} selected pairs with graph-theory methods based on the turbulent atmospheric variance.

The natural objective for pair selection is the \emph{coherence} of each candidate pair, since coherence directly governs phase noise variance, unwrapping success, and the per-pair variance entering the SBAS inversion.
Coherence can also be predicted in advance from SLC-only features: the similarity of the amplitude (speckle) patterns of the two single-look complex (SLC) images provides a fast coherence estimate~\cite{Guarnieri1997}, and decorrelation grows with temporal and perpendicular baseline~\cite{Zebker1992,Rocca2007,Morishita2015}; together these capture the dominant contributions to decorrelation, and none of these features requires forming or unwrapping an interferogram.
Single-pair coherence prediction is now essentially solved: a random forest combining these features achieves out-of-sample $R^2 \sim 0.86$ on real Sentinel-1 data.
Wang et al.~\cite{Wang2025} recently used coherence predicted from NDVI and spatiotemporal baselines to select interferograms.
The remaining open question is how to combine that prediction with the network-design requirements of SBAS.

The simplest way to use the prediction, keeping the pairs with the highest predicted coherence, turns out to be a poor choice at realistic budgets: the highest-coherence pairs are concentrated at the shortest time separations, so the budget is spent on many redundant short pairs while many acquisition dates are left without any interferogram, and the SBAS inversion either fails or recovers only part of the time series.
In this paper we therefore treat pair selection as the design of a network whose nodes are the acquisition dates and whose links are the selected pairs, weighted by their predicted coherence.
Our selection starts from a maximum spanning tree of this network, i.e.\ the set of links of highest total predicted coherence that connects all dates without redundancy, computed with Kruskal's greedy algorithm~\cite{Kruskal1956}.
It then adds high-coherence pairs until every date is covered by at least $k$ interferograms, and spends any remaining budget on the best remaining pairs.
We also consider a variant in which the connecting backbone is the Delaunay triangulation instead of the maximum spanning tree.
We compare both variants with the main classical baseline methods of the literature and with pure coherence ranking, using a semi-synthetic benchmark in which synthetic deformation is embedded in real Sentinel-1 phase over Colorado, complemented by a fully synthetic benchmark presented in the Supplementary.
Section~\ref{sec:method} describes the coherence predictor and the selection algorithm, Section~\ref{sec:results} presents the benchmark results, and Section~\ref{sec:discussion} discusses their implications and limitations.

\section{Graph-based pair selection}
\label{sec:method}

\subsection{Coherence prediction}
\label{sec:method:coh}

Consider an archive of $N$ SAR acquisitions of the same area.
Any two acquisitions form a candidate pair $i$, and the archive contains $\binom{N}{2}$ candidate pairs.
For each candidate pair, single-pair interferometric coherence can be predicted from SLC-only features~\cite{Guarnieri1997,Zebker1992}, that is, from the two aligned single-look complex images and their acquisition geometry, without forming the interferogram.
This is what makes coherence prediction useful for pair selection: evaluating these features for all candidate pairs costs a small fraction of forming and unwrapping even a single interferogram per pair, so the predictor can screen the full candidate set before any of the processing budget is spent.
The per-pixel interferometric coherence varies across the scene, so the predictor target has to be a scalar summary of the per-pixel coherence map.
We compared eight summary statistics: scene-wide median, mean, lower-quartile, scene-wide fraction above $0.5$, Fisher-information-weighted mean, scene-wide standard deviation (as a $1-\sigma$ quality proxy), and deforming-area median and mean.
Within the central-tendency family (scene median, scene mean, deforming-area median, deforming-area mean) the four summaries are statistically tied, with the worst summary in the family within $\sim 3$~mm RMSE of the best on the semi-synthetic benchmark and within $\sim 1$~mm on the fully synthetic one.
Pessimistic summaries (lower-quartile, fraction above $0.5$, Fisher-information-weighted mean, $1-\sigma$) consistently degrade downstream performance by $5$--$30\%$ in RMSE because they over-penalize low-$\gamma$ pairs and starve the resulting network.
We therefore use the scene-wide median throughout the paper; this is robust to outliers and indistinguishable from the other central-tendency summaries in our experiments.
We denote by $\hat\gamma_i \in [0, 1]$ the value returned by the predictor for pair $i$.

We compare four predictors of increasing sophistication (details in Supplementary Section~S1).
(i)~An exponential decay in temporal baseline, $\hat\gamma = \alpha \exp(-\Delta t / \tau) + \beta$, which encodes the classical observation that coherence decreases with the time elapsed between the two acquisitions, towards a floor $\beta$, with a characteristic decorrelation time $\tau$.
(ii)~Single-look amplitude correlation~\cite{Guarnieri1997}, the pixel-wise correlation between the amplitudes of the two images: if the backscattered intensity pattern of the surface has not changed, the phase is also likely to be stable.
(iii)~An isotonic-regression calibration of amplitude correlation, i.e.\ a monotone (non-decreasing) mapping learned from data, which corrects the systematic over-estimation of coherence by amplitude correlation while preserving the ranking of the pairs.
(iv)~A random forest, a standard machine-learning regressor that averages many decision trees, combining $\Delta t$, $B_\perp$, amplitude correlation, and amplitude noise features.
All predictors are trained per-realization on a held-out subset of $400$ of the $\binom{N}{2}$ candidate pairs, whose true coherence we observe.
All four achieve top-quartile rank-order accuracy above $0.6$ on real Sentinel-1 data (with the random forest reaching $0.93$) and produce essentially indistinguishable downstream SBAS results.
\textbf{Throughout the paper, and in both benchmarks, we use the random forest predictor (iv) for $\hat\gamma_i$.}
The binding constraint sits at the network-design step that follows, so we treat $\hat\gamma_i$ as a given per-pair scalar in the remainder of this section.

\subsection{Problem formulation}
\label{sec:method:problem}

The $N$ acquisition dates $t_1, \ldots, t_N$ are regarded as the nodes $\mathcal{V}$ of an undirected graph, whose possible edges are the candidate pairs $\mathcal{C} = \binom{\mathcal{V}}{2}$.
Each candidate pair $i = (a, b) \in \mathcal{C}$ has predicted coherence $\hat\gamma_i$, temporal baseline $\Delta t_i = |t_b - t_a|$, and (where available) perpendicular baseline $B_{\perp,i}$.
The candidate set has $|\mathcal{C}| = \binom{N}{2} \approx N^2/2$ pairs (over $11{,}000$ for $N = 150$), and pair selection is the choice of a subset $\mathcal{S} \subseteq \mathcal{C}$ with budget
\begin{equation}
|\mathcal{S}| \;=\; K \;\ll\; \binom{N}{2} \, ,
\label{eq:budget}
\end{equation}
where $K \sim 150$--$500$ is the practical operational range.
We write $\mathcal{G}_\mathcal{S} = (\mathcal{V}, \mathcal{S})$ for the graph formed by the dates and a selected subset $\mathcal{S}$.

The chosen subset $\mathcal{S}$ is processed end-to-end and inverted for the per-date displacement $d_k(x,y)$ at each pixel via the standard SBAS design~\cite{Berardino2002},
\begin{equation}
\phi_i(x, y) \;=\; \sum_{k=1}^N A_{i,k}\, d_k(x, y) \;+\; \varepsilon_i(x, y) \, ,
\label{eq:sbas}
\end{equation}
where $\phi_i$ is the unwrapped phase of pair $i \in \mathcal{S}$, $A_{i,k} = +1$ if $k$ is the later date of pair $i$ and $-1$ if the earlier date, and $\varepsilon_i$ is the per-pair phase noise.
The variance of $\varepsilon_i$ is well approximated by the Cram\'er-Rao bound,
\begin{equation}
\sigma^2_{\varepsilon_i} \;\propto\; \frac{1 - \gamma_i^2}{\gamma_i^2} \, ,
\label{eq:fisher}
\end{equation}
so high-coherence pairs carry low-noise observations of the date displacements.

Two requirements on $\mathcal{S}$ therefore compete.
First, each retained edge should have high $\hat\gamma_i$, both because low-coherence pairs contribute noise via Eq.~\eqref{eq:fisher} and because they are more likely to fail unwrapping in the first place.
Second, the graph $\mathcal{G}_\mathcal{S}$ must be connected and have sufficient per-date redundancy for the inversion of Eq.~\eqref{eq:sbas} to be well-posed.
Classical baselines satisfy one criterion or the other (ranking by coherence ignores connectivity, while Delaunay or $\Delta t$-bounded baselines ignore quality) but not both.

\subsection{Coherence-weighted MST with $k$-redundant densification}
\label{sec:method:graph}

We propose to use predicted coherence as the edge weight of an explicit spanning structure, built in three phases.

The first phase fixes connectivity by selecting a maximum spanning tree (MST) of the candidate graph.
A spanning tree is a set of edges that connects all nodes of a graph without forming any loop; with $N$ nodes it always contains exactly $N - 1$ edges, so every date is reached by exactly one path from any other date.
Among all possible spanning trees, the maximum spanning tree is the one whose edges have the largest total weight, here the largest total predicted coherence:
\begin{equation}
\mathcal{S}_{\mathrm{MST}} \;=\; \arg\max_{\substack{\mathcal{S} \subseteq \mathcal{C} \\ |\mathcal{S}| = N - 1 \\ \mathcal{G}_\mathcal{S} \text{ connected}}} \;\; \sum_{i \in \mathcal{S}} \hat\gamma_i \, .
\label{eq:mst}
\end{equation}
In other words, the MST is the cheapest way (in number of interferograms) to link every date to every other one, while using the best-predicted pairs to do so.
We compute it in $\mathcal{O}(N^2 \log N)$ time with Kruskal's algorithm~\cite{Kruskal1956}: sort all candidate edges by descending $\hat\gamma_i$ and add each edge that does not close a loop, until $|\mathcal{S}_{\mathrm{MST}}| = N - 1$.
This greedy procedure is exact for Eq.~\eqref{eq:mst}: no other spanning tree has higher total predicted coherence.

A spanning tree alone, however, has only one edge per date on average: the system of Eq.~\eqref{eq:sbas} is then exactly determined, with no redundancy to average out the noise of individual pairs or to absorb an unwrapping error, which propagates to every later date.
The second phase therefore densifies $\mathcal{S}_{\mathrm{MST}}$ until every date has at least $k$ incident edges, while preferring high-coherence pairs.
Writing the degree of date $a$ in a network $\mathcal{S}$ as $d_a(\mathcal{S}) = |\{ i \in \mathcal{S}\,:\, a \in i\}|$, we add the highest-coherence remaining candidates subject to the per-date redundancy constraint
\begin{equation}
\mathcal{S}_{\mathrm{red}} \;=\; \mathcal{S}_{\mathrm{MST}} \cup \bigl\{ i = (a, b) \,:\, d_a(\mathcal{S}) < k \;\;\text{or}\;\; d_b(\mathcal{S}) < k \bigr\} \, ,
\label{eq:kspanner}
\end{equation}
processing candidates again in descending $\hat\gamma_i$ order.
We use $k = 3$ as the default redundancy target, so that every date is constrained by several interferograms; the SBAS inversion is known to become less stable as the number of interferograms approaches the number of acquisitions~\cite{Schmidt2003}.

The third phase uses any remaining budget to push the mean coherence of the network higher.
After Phases~1 and~2 the network is connected and has the required per-date redundancy, so additional edges can be added freely without disturbing those guarantees: the final selection appends the top-$\hat\gamma$ remaining edges until the budget is exhausted,
\begin{equation}
\mathcal{S}_{\mathrm{sel}} \;=\; \mathcal{S}_{\mathrm{red}} \cup \arg\max_{\substack{\mathcal{S}' \subseteq \mathcal{C},\; \mathcal{S}' \cap \mathcal{S}_{\mathrm{red}} = \emptyset \\ |\mathcal{S}'| = K - |\mathcal{S}_{\mathrm{red}}|}} \sum_{i \in \mathcal{S}'} \hat\gamma_i \, ,
\label{eq:fill}
\end{equation}
giving $|\mathcal{S}_{\mathrm{sel}}| = K$.
Once the predicted coherences $\hat\gamma_i$ are available, the selection itself is dominated by the initial sort and the Kruskal union-find, runs in $\mathcal{O}(N^2 \log N)$ time, and completes in under a second on a single CPU core for an archive of $N = 150$ dates and $K = 500$ pairs.
This timing excludes the computation of the SLC amplitude features and the random-forest prediction of $\hat\gamma_i$, which are performed once per archive beforehand and, like the selection, do not require forming or unwrapping any interferogram.
Equation~\eqref{eq:mst} guarantees connectivity, Eq.~\eqref{eq:kspanner} enforces per-date redundancy, and Eq.~\eqref{eq:fill} maximizes coherence within the remaining budget.

A natural variant of the same recipe replaces the coherence-weighted MST of Eq.~\eqref{eq:mst} with the Delaunay triangulation of the acquisition geometry in the normalized $(t, B_\perp)$ plane.
The Delaunay triangulation is a fixed graph determined by acquisition timing alone, so it gives full date coverage without using $\hat\gamma_i$ as the connectivity criterion, but it pays the cost of forcing some long-baseline edges that the MST would have refused.
On the fully synthetic benchmark (Supplementary Section~S2) the Delaunay backbone outperforms the MST backbone at small budgets: there, the simulated pair quality degrades smoothly and in the same way for all pairs as the time and orbital separations increase, with no particular dates or pairs that are much worse than their neighbors, so a network built from the acquisition geometry alone is already well adapted.
On the semi-synthetic real-data noise of Section~\ref{sec:results:semisynth} the MST backbone is better, because the real noise has localized pockets of high decorrelation that the MST avoids and the Delaunay backbone is forced to span.
We report both variants throughout the Results.
Three further ablations are described in Supplementary Section~S3: MST-only (no $k$-spanner densification, only Eq.~\eqref{eq:mst} followed by Eq.~\eqref{eq:fill}), $k$-spanner only (Eq.~\eqref{eq:kspanner} followed by Eq.~\eqref{eq:fill}, without the MST backbone), and coverage-greedy (a multi-pass growing variant that maximizes $\hat\gamma_i \cdot (1 + \min_a d_a)^{-1}$ at each step).
They perform very similarly to MST + $k$-spanner on every benchmark.

\section{Results}
\label{sec:results}

We evaluate our coherence-weighted MST + $k$-spanner (MST-backbone variant) and the Delaunay + $k$-spanner (Delaunay-backbone variant) against six classical baselines (sequential, $\Delta t$ threshold as in SBAS~\cite{Berardino2002}, two-tier, Delaunay~\cite{Pepe2006}, dyadic Delaunay~\cite{Lee2023}, closure-optimal) and against pure coherence ranking.
The main text reports a semi-synthetic benchmark in which synthetic deformation is observed through the coherence and phase-noise statistics of a real Sentinel-1 stack.
A fully synthetic benchmark with a parametric per-pixel coherence model ($200$ samples of $N = 150$ dates, per-sample atmospheric noise level between $1.5$ and $4.0$~rad) is presented in Supplementary Section~S2.
It leads to the same main conclusion: the two proposed variants outperform the classical baselines at small budgets, with the Delaunay-backbone variant reducing the median displacement RMSE by $\sim 30\%$ with respect to the next-best classical strategy at $K = 50$--$150$ pairs, and all reasonable strategies converging at large budgets.
Every strategy uses the same random forest coherence predictor of Section~\ref{sec:method:coh}, the same weighted SBAS inversion (Eqs.~\eqref{eq:sbas}--\eqref{eq:fisher}), and the same four scalar quality metrics: pixel-wise displacement RMSE, LOS velocity RMSE, temporal coherence, and the Pearson correlation between recovered and reference displacement, plus spatial- and temporal-profile correlation along a transect through the deforming region.

\subsection{Realistic-noise benchmark}
\label{sec:results:semisynth}

\begin{figure*}[!t]
\centering
\includegraphics[width=\textwidth]{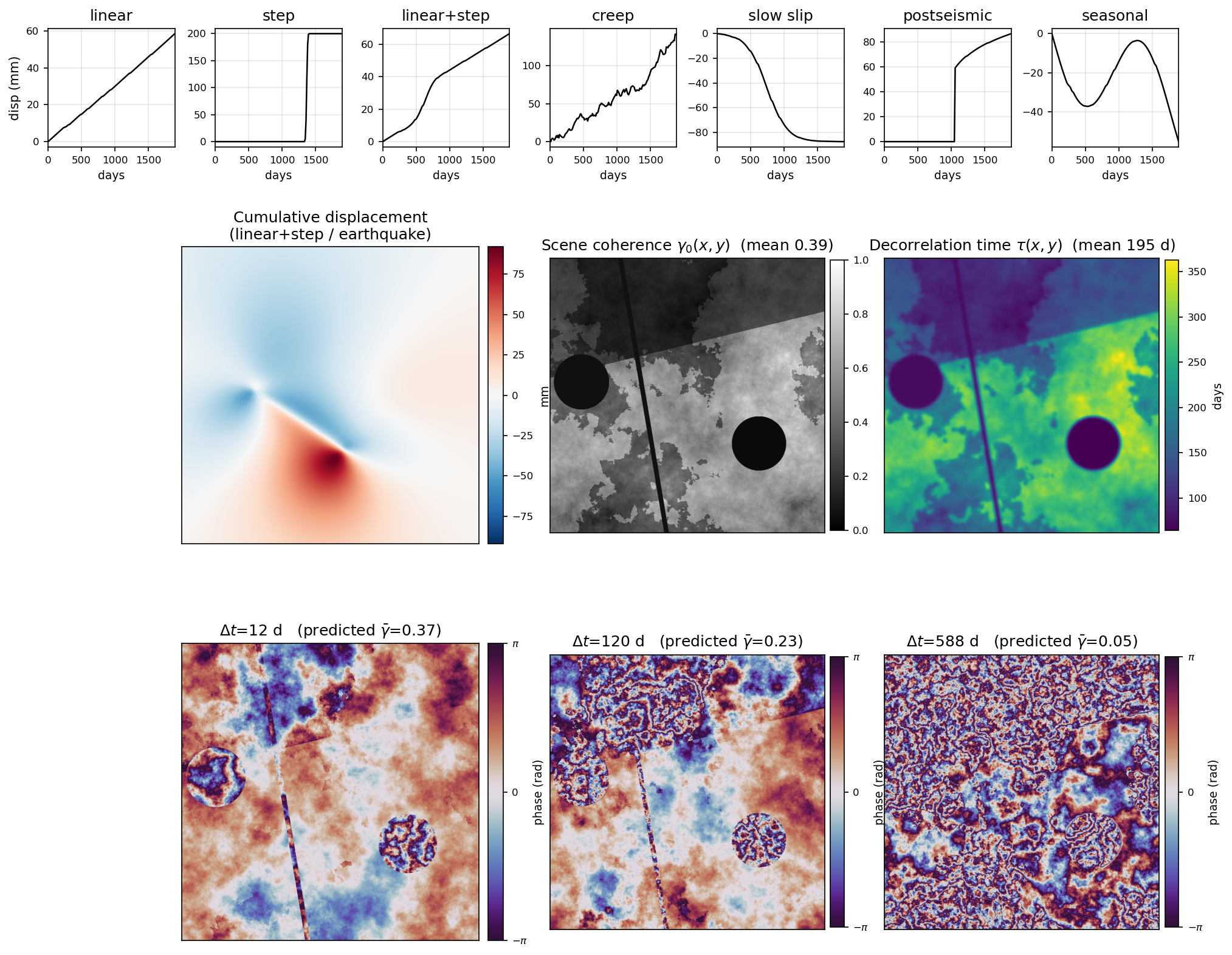}
\caption{\textbf{Synthetic database.}
(a) Per-sample temporal displacement profiles, illustrated on representative samples drawn from each of the seven non-trivial profile types.
(b) For one detail sample (linear+step on a strike-slip dislocation source): cumulative ground displacement, scene coherence $\gamma_0(x, y)$, and decorrelation time $\tau(x, y)$.
(c) Wrapped interferograms for the same sample at three temporal baselines ($\Delta t = 12, 120, 588$~d); the predicted mean coherence $\bar{\hat\gamma}$ falls from $0.37$ to $0.05$ as the pair becomes longer.}
\label{fig:synth_data}
\end{figure*}

A fully synthetic benchmark replaces real interferometric noise with a parametric per-pixel coherence model (Kolmogorov atmosphere and per-pixel exponential decorrelation).
A reasonable criticism is to ask whether the strategy ordering it produces survives once the noise is drawn from a real archive instead, where residual atmosphere, topographic-correlated phase and small unwrap-induced offsets contaminate every pair.
To address this we built a semi-synthetic benchmark in which synthetic deformation is embedded in real, ADMM-unwrapped, atmospherically-corrected Sentinel-1 phase from a $65$-date archive over Collbran, Colorado (frame 124), drawing per-realization phase data from two contrasting regions of the same archive: a low-coherence mountainous region and a higher-coherence stable region.
The synthetic deformation fields are generated as in the fully synthetic benchmark (Supplementary Section~S2): a randomly drawn spatial source (Okada dislocation or Mogi point source) combined with one of nine temporal displacement profiles (linear, step, linear+step, creep, slow slip, postseismic, seasonal, subsidence decay, earthquake). Fig.~\ref{fig:synth_data} illustrates these deformation fields together with the parametric coherence model of the fully synthetic benchmark.
The deformation magnitude is forced large ($\max$ fringes drawn from $[40, 80]$, with a re-roll until the final-date peak $|d| \ge 300$~mm) so that the synthetic signal dominates the residual noise of each individual pair; on each realization we further keep \emph{every} candidate pair, including those whose unwrapping was imperfect, so the strategy comparison directly tests which method avoids those degraded pairs through its coherence ranking rather than through external pair filtering.

On each realization we draw $N \sim U[20, 65]$ dates uniformly at random; we compute amplitude correlation on the $N$-date subset and fit the random-forest coherence predictor of Section~\ref{sec:method:coh} on a held-out subset of pairs whose true coherence we observe.
The same synthetic deformation field is added (without re-wrapping) to the real per-pair phase of both the mountainous and the stable regions, and the resulting unwrapped phase is inverted with the weighted SBAS pipeline of Eqs.~\eqref{eq:sbas}--\eqref{eq:fisher}.
We run $500$ paired realizations (median $N = 42$, median peak $|d| = 596$~mm) and sweep budget fractions $f = K / \binom{N}{2} \in \{0.025, 0.05, 0.10, 0.20, 0.40, 0.80\}$, where $N$ is the per-realization date count.
The random forest predictor reaches median Pearson correlation $0.985$ on both regions, consistent with its out-of-sample accuracy on real data (Supplementary Section~S1).

\begin{figure*}[!t]
\centering
\includegraphics[width=\textwidth]{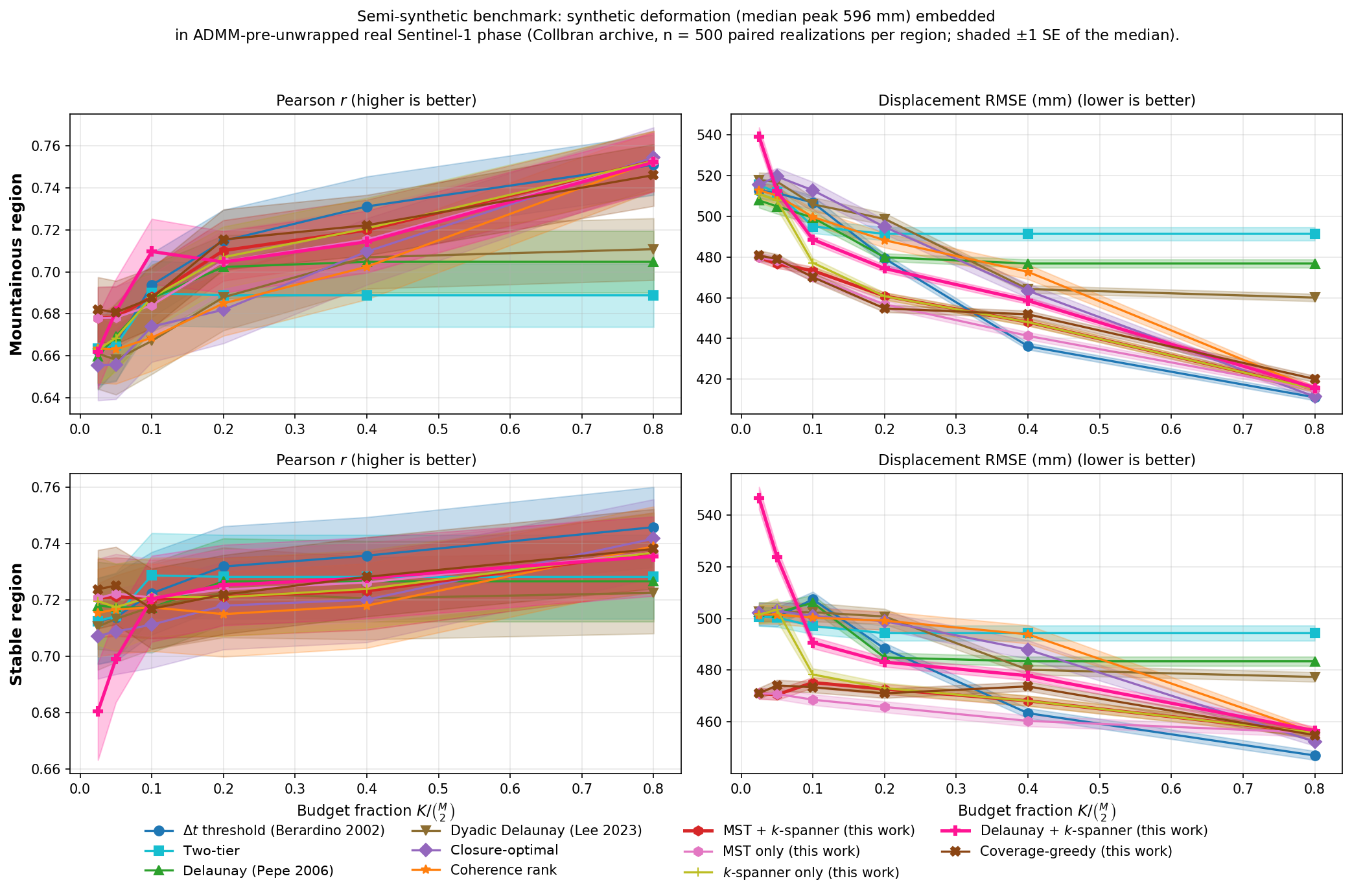}
\caption{\textbf{Semi-synthetic benchmark: strategy comparison.}
Pearson $r$ and displacement RMSE as a function of budget fraction $f = K / \binom{N}{2}$, with one line per strategy and the shaded band showing $\pm 1$ standard error of the median (the per-sample inter-quartile range is much wider than the curves, substantially wider than the between-strategy differences, and is not informative for comparing strategies; the standard error of the median is the right uncertainty band for the comparison).
Top row: mountainous region of the Collbran archive (low coherence); bottom row: stable region (higher coherence).
Each line is the across-realization median over $500$ paired realizations (median $N = 42$ dates per realization, same synthetic deformation embedded in both regions).
The proposed MST + $k$-spanner is shown in red.}
\label{fig:semisynth_bench}
\end{figure*}

Two observations emerge from Fig.~\ref{fig:semisynth_bench}.
First, from comparing displacement correlation (Pearson $r$), all strategies cluster in a narrow band ($0.35$--$0.43$ across both regions and all budgets), reflecting that the shape of the synthetic deformation is recovered by every reasonable strategy.
On displacement RMSE, the metric that captures the amplitude part of the recovery, which is where the real-noise residual matters, the strategy spread is much wider ($\sim 50$~mm across strategies at $f = 0.10$ on the mountainous region) and the curves are clearly distinguishable.
We therefore lead with RMSE in this subsection while reporting both metrics in Fig.~\ref{fig:semisynth_bench}.

Second, on this realistic noise the MST-backbone variants (MST + $k$-spanner and the MST-only ablation) and the coverage-greedy variant share the top of the ranking at small budgets in both regions, and stay there through $f = 0.20$.
On the mountainous region at $f = 0.10$ the leaders are MST-only at $467.6$~mm, coverage-greedy at $468.7$~mm and MST + $k$-spanner at $471.3$~mm, followed by the $k$-spanner-only ablation ($476.0$~mm) and Delaunay + $k$-spanner ($488.3$~mm); the classical baseline methods follow at $494$--$513$~mm (two-tier $494.1$, Delaunay $498.5$, coherence ranking $498.9$, dyadic Delaunay $505.4$, $\Delta t$ threshold $506.2$, closure-optimal $513.4$), giving a $\sim 30$~mm lead for the MST family ($\sim 6\%$).
On the stable region the same three variants again share the top at $f = 0.10$ (MST-only $467.2$, coverage-greedy $471.7$, MST + $k$-spanner $473.4$), $30$~mm clear of the classical baseline methods (in the $497$--$507$~mm band).
At larger budgets ($f \ge 0.40$) the strategies that can grow ($\Delta t$ threshold, coherence ranking, closure-optimal, the MST family) converge to $\sim 410$~mm on mountainous and $\sim 450$--$460$~mm on stable; Delaunay plateaus at $476$~mm and two-tier at $490$~mm because their natural edge sets are exhausted.
The $\Delta t$ threshold catches up by $f = 0.80$ and slightly edges ahead in both regions ($406.9$~mm vs $410.7$~mm on mountainous, $444.5$~mm vs $452.8$~mm on stable), but at the small budgets where pair selection actually matters the MST-backbone variants are the clear best.

The ordering of the two backbones differs from the fully synthetic benchmark (Supplementary Section~S2): on real-data noise the MST backbone is the best spanning structure, whereas on the parametric synthetic noise the Delaunay backbone was.
The real-data noise has localized pockets of high decorrelation (residual atmosphere, unwrap-induced offsets) that the MST avoids by routing through high-$\hat\gamma_i$ short pairs, while the Delaunay backbone is forced to span them and pays a $\sim 30$~mm RMSE penalty.
In the parametric synthetic, by contrast, pair quality depends smoothly on the time and orbital separations alone, so the Delaunay triangulation of the acquisitions already captures the network structure.
The semi-synthetic advantage is the strongest empirical case for the method because the noise structure that drives the gap is exactly what a pair-selection strategy can or cannot work around \emph{a priori}, before any unwrapping or SBAS inversion is run.

\begin{figure*}[!t]
\centering
\includegraphics[width=\textwidth]{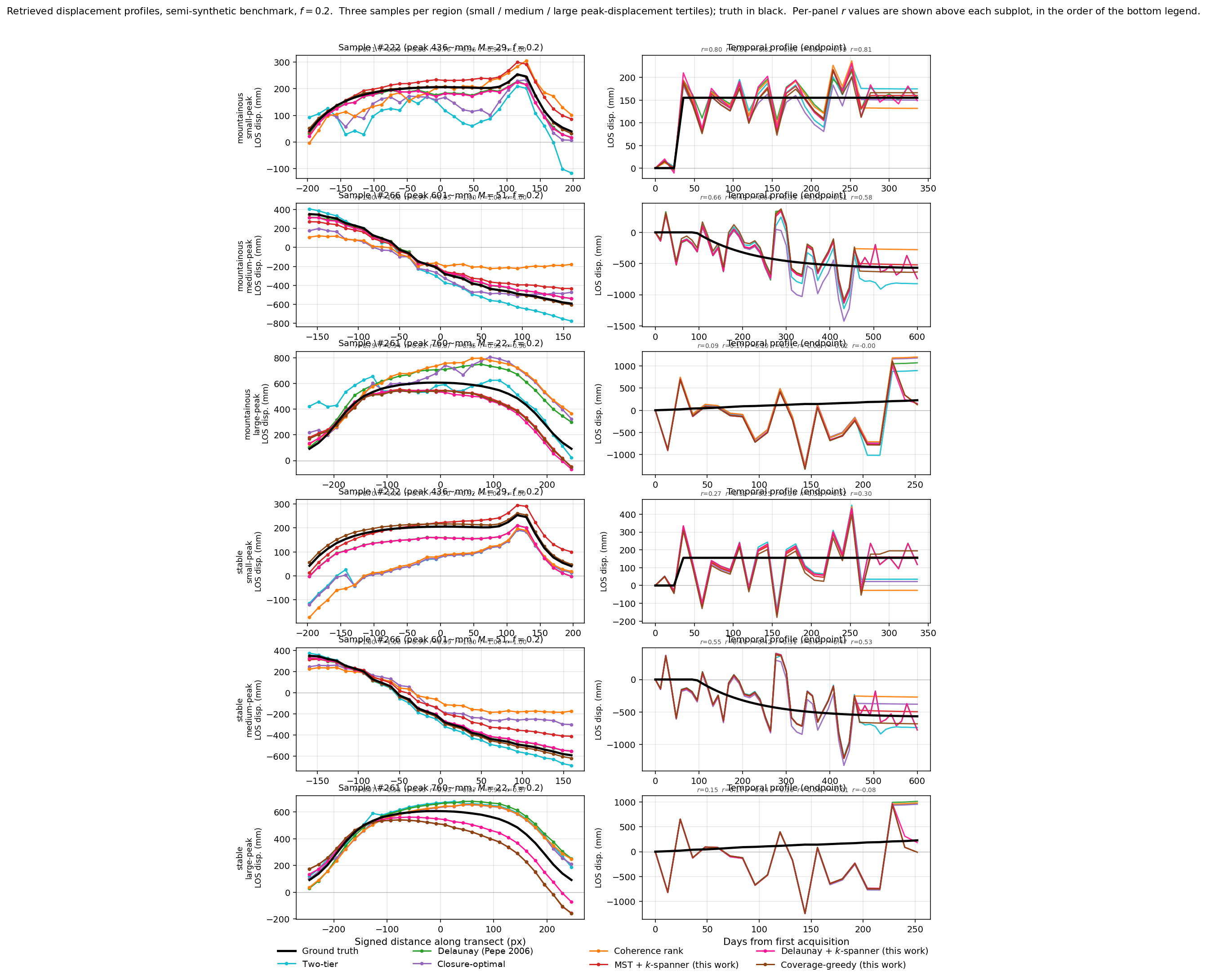}
\caption{\textbf{Retrieved displacement profiles, semi-synthetic benchmark, $f = 0.20$.}
For each region (top three rows: mountainous; bottom three: stable) we show three representative realizations spanning small / medium / large synthetic-peak tertiles.
Left column: spatial profile along a transect across the deforming region of the ground truth.
Right column: temporal profile at the most-informative endpoint.
Ground truth in black, four representative strategies overlaid.
The MST + $k$-spanner is shown in red.}
\label{fig:semisynth_profiles}
\end{figure*}

A more direct quality check than the scalar metrics of Fig.~\ref{fig:semisynth_bench} is the per-sample displacement profile, defined by a small rectangular transect placed across the deforming region of the ground truth: a straight line connecting argmax($+d$) and argmax($-d$) for two-lobed events such as Okada earthquakes, or the principal axis through argmax($|d|$) trimmed to the deformation support for single-sign events such as Mogi subsidence.
We average the recovered displacement over this rectangle along its short axis to produce two 1D profiles per sample: a \emph{spatial} profile (cumulative displacement versus distance along the transect, end-of-series minus start-of-series) and a \emph{temporal} profile (displacement versus time at the most-informative endpoint of the transect, i.e.\ the side with the larger final $|d|$).
Fig.~\ref{fig:semisynth_profiles} shows these profiles for representative samples from each region.

\begin{figure*}[!t]
\centering
\includegraphics[width=\textwidth]{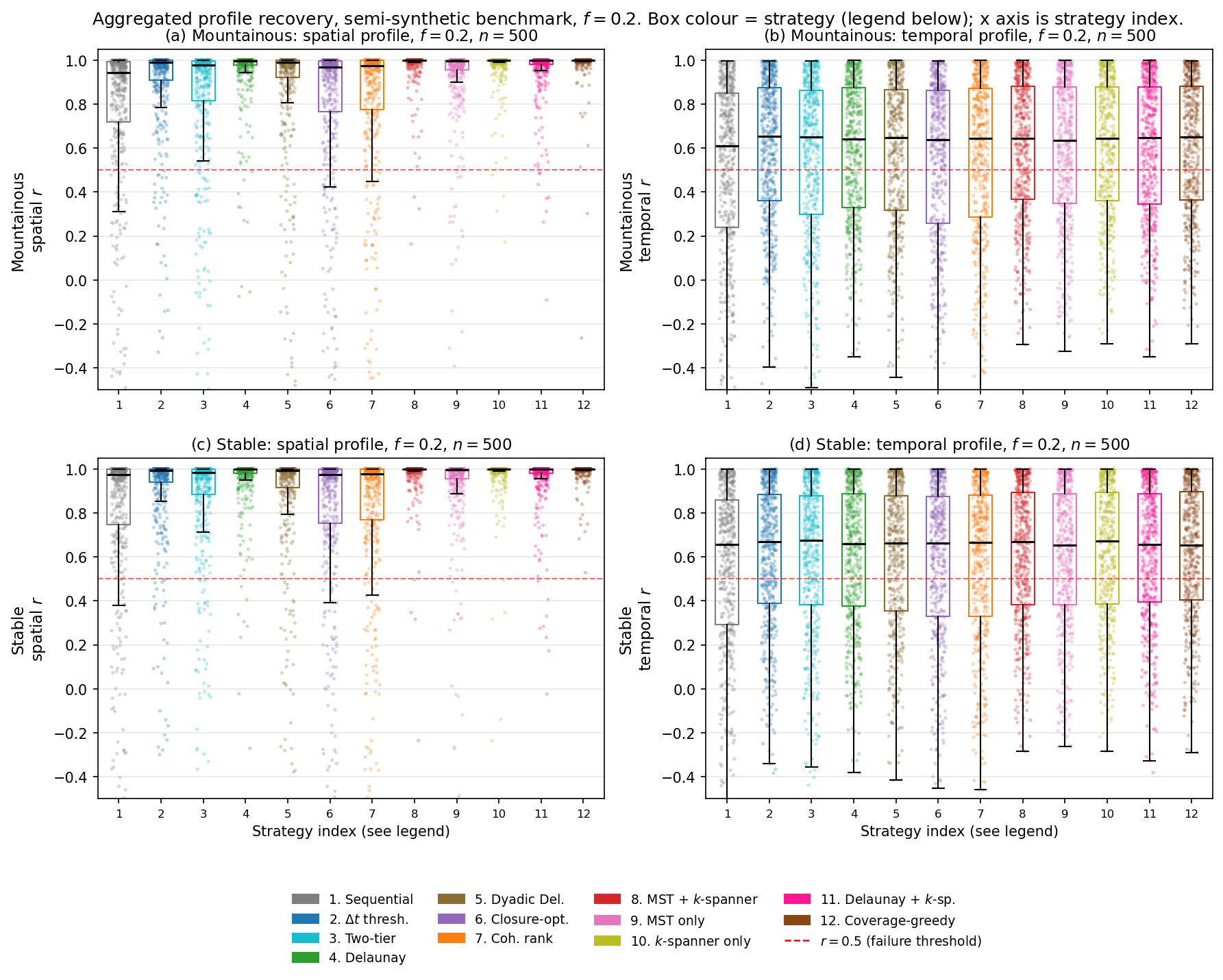}
\caption{\textbf{Aggregated profile recovery statistics, semi-synthetic benchmark, $f = 0.20$.}
For each of the $500$ realizations we compute the per-sample Pearson correlation between the recovered and true spatial profile (cumulative displacement along the transect; left column) and temporal profile (displacement vs time at the most-informative endpoint; right column).
Top row: mountainous region; bottom row: stable region.
The red dashed line marks the $r = 0.5$ threshold.}
\label{fig:semisynth_profile_xs_stats}
\end{figure*}

To complement the qualitative per-sample view, Fig.~\ref{fig:semisynth_profile_xs_stats} aggregates the spatial- and temporal-profile Pearson $r$ across all $500$ semi-synthetic realizations in both regions.
The spatial profile (cumulative displacement along the transect) is recovered cleanly on real noise: median spatial $r$ at $f = 0.20$ is $0.97$--$0.98$ for the MST-family variants (MST + $k$-spanner, MST-only, $k$-spanner only, coverage-greedy) and $0.92$--$0.97$ for the classical baseline methods, in both regions.
The full transect-flat correlation (combining all 30 transect points and all $N$ dates per realization) shows the same ordering more clearly: median profile $r$ at $f = 0.20$ on the mountainous region is $0.71$--$0.72$ for the four MST-family leaders and $0.65$--$0.71$ for the classical baseline methods; on the stable region $0.72$--$0.73$ for the MST family and $0.71$--$0.73$ for the classical baseline methods.
The family-aggregate spatial-profile $r$ is $+0.020$ higher for the MST family than for the classical baselines averaged over $f \in \{0.05, 0.10, 0.20\}$ on the mountainous region and $+0.008$ higher on the stable region, with the gap concentrated at the smaller budgets (the classical methods catch up at $f \ge 0.40$ as expected from Fig.~\ref{fig:semisynth_bench}).
The temporal profile is harder for every strategy (medians cluster between $0.59$ and $0.67$ depending on budget and region), reflecting that the time evolution at a single transect point is dominated by atmospheric residuals that no pair-selection strategy can fully overcome, but the strategy ordering carries over.

\section{Discussion}
\label{sec:discussion}

\subsection{Pair selection is a network design problem, not a quality-maximization problem}

The unifying message of both benchmarks is that pure top-$K$ ranking by any predicted coherence summary (median, mean, lower-quartile, fraction above $0.5$, Fisher-weighted) is structurally degenerate at small budgets, because the highest-$\hat\gamma$ pairs are systematically concentrated in the short-$\Delta t$ corner of the candidate graph and leave many dates uncovered.
The best classical baseline, Delaunay triangulation of the $(t, B_\perp)$ plane, gets around this by fixing the spanning structure ahead of time but pays the cost of forcing some long-baseline edges that the coherence weights would have refused.
The proposed family of methods (MST + $k$-spanner, MST-only, Delaunay + $k$-spanner, coverage-greedy) does both: it uses $\hat\gamma_i$ as the edge weight of an explicit spanning structure (Eq.~\eqref{eq:mst} and its Delaunay variant) and densifies with high-$\hat\gamma_i$ short pairs.
The choice of spanning structure depends on the noise distribution: when pair quality degrades smoothly and uniformly with time and orbital separation, as in our parametric synthetic benchmark, the Delaunay backbone is best because the network structure is then determined by acquisition geometry alone; on real Sentinel-1 noise with localized pockets of high decorrelation, the MST backbone is better because it routes around them through high-$\hat\gamma_i$ pairs.
The MST-only ablation (no $k$-spanner densification) performs essentially as well as MST + $k$-spanner on every metric we report, confirming that the binding constraint is the spanning structure rather than the densification policy.
Coverage-greedy, which grows the network one edge at a time maximizing $\hat\gamma_i \cdot (1 + \min_a d_a)^{-1}$, is also competitive throughout, with similar properties to the MST-backbone variants.
All four share the ``graph-aware backbone + coherence-weighted densification'' pattern that distinguishes them from the classical baseline methods, which is the operationally important takeaway.

The eight-summary comparison further sharpens the point.
Within the central-tendency family (scene median, scene mean, deforming-area median, deforming-area mean) all four summaries are statistically tied on both benchmarks, while pessimistic summaries (lower-quartile, fraction above $0.5$, Fisher-information-weighted, $1-\sigma$) hurt downstream performance by $5$--$30$\% in RMSE because they over-penalize low-$\gamma$ pairs.
The summary statistic is therefore a free parameter within the central-tendency family, and the network-design step is where the gains are made.
The random forest predictor accuracy on held-out pairs is $R \sim 0.99$ on both benchmarks, so the predictor is not the binding constraint either: the binding constraint is the topology of the selected subset.

\subsection{Comparison with prior coherence-based methods}

Prior coherence-based methods use coherence either to accept or reject individual pairs (Wu et al.~\cite{Wu2019coh} evaluate the coherence of point targets in a small feature region to select pairs among all possible combinations; Wang et al.~\cite{Wang2022coh} replace the fixed temporal baseline of SBAS by a constraint on the average coherence between images; Zhang et al.~\cite{Zhang2023coh} use a coherence threshold that follows its monthly variations) or as a filter applied after a baseline-based selection (Smittarello et al.~\cite{Smittarello2022} narrow the classical baseline selection with a coherence proxy).
In both cases the coherence prediction does not enter the network topology directly: it removes individual edges from a network whose structure has already been fixed by some other criterion.
The methods proposed here treat $\hat\gamma_i$ instead as the weight of an explicit spanning structure: a maximum spanning tree (Eq.~\eqref{eq:mst}), a $k$-spanner densification (Eq.~\eqref{eq:kspanner}), and a final coherence-greedy fill (Eq.~\eqref{eq:fill}), and the gains we report come from this combination of $\hat\gamma_i$ as a continuous weight \emph{plus} a connectivity guarantee, not from $\hat\gamma_i$ alone.
Coherence-maximizing spanning trees themselves predate this work~\cite{Refice2006,Perissin2012,Yunjun2019,Youm2020}.
Relative to these, the selection studied here is formulated for a fixed interferogram budget, predicts the edge weights from SLC-derived features with a random forest before any interferogram is formed, adds the $k$-redundant densification of Eq.~\eqref{eq:kspanner}, and is benchmarked against classical strategies on synthetic and real-noise data.
Smittarello et al.~\cite{Smittarello2022} also use graph-theory methods, but to balance the use of each image as primary and secondary within a baseline-based network, rather than to build the network from the predicted coherence of each pair.

\subsection{Limitations}

Three limitations are worth mentioning.
First, the semi-synthetic benchmark is built on a single Sentinel-1 frame over Collbran, Colorado.
The frame contains two contrasting noise regimes (mountainous and stable) that we treat as separate datasets, so the comparison covers a range of coherence and atmospheric conditions, but the per-pair noise statistics ultimately come from a single archive and a single track.
Whether the MST-vs-Delaunay regime flip we report generalizes to other archives, particularly to longer time spans or different climatic regions, remains to be checked on additional datasets.
Second, the systematic phase bias documented in the PS / phase-linking literature~\cite{DeZan2015,Ansari2021,Zheng2022,Maghsoudi2022} is in principle a concern for any coherence-based selection: pairs at short $\Delta t$ carry a small residual phase contribution from the inter-acquisition fading signal that biases the SBAS displacement estimates.
The $k$-spanner densification of Eq.~\eqref{eq:kspanner} biases the network towards short-$\Delta t$ pairs and would in principle inflate this bias, but the bias enters at higher order in the noise budget than the leading per-pair decorrelation noise and our benchmark RMSE is dominated by the latter; an empirical quantification of the residual fading-signal bias under MST + $k$-spanner selection is a useful direction for follow-up work.
Third, our experiments use $N = 150$ dates on the synthetic benchmark and $N = 20$--$65$ dates on the semi-synthetic benchmark; behavior at much larger $N$ (e.g., 5-yr+ Sentinel-1 archives with $N > 300$) where the candidate set grows to $\sim\!50{,}000$ pairs is not exercised here.
The MST construction itself remains $\mathcal{O}(N^2 \log N)$ at any scale, so the algorithm scales; the open question is whether the optimal budget fraction shifts with $N$.

\subsection{Outlook}

A natural extension is per-pixel pair selection: the per-pixel coherence map is already computed in pre-processing for the predictor target of Section~\ref{sec:method:coh}, and the MST construction can be run per-pixel on a sub-sampled grid to produce per-pixel selected networks.
This would localize the network design to the specific deformation region and is expected to be most useful in scenes with strong spatial coherence heterogeneity (vegetation/rock boundaries, urban/agricultural mixtures).
A second extension is multi-track joint design: the MST formulation extends naturally to a joint graph spanning multiple tracks and orbits, with the edge weights penalizing cross-track pairs by the appropriate phase offset.
Finally, joint design with phase-linking pre-processing~\cite{Mirzaee2023} is an open question: phase-linking changes the per-pair noise statistics, and the optimal pair-selection topology under phase-linked SLCs may differ from the standard SLC case.

\section{Conclusion}
\label{sec:conclusion}

We have shown that pair selection for SBAS InSAR time series is best framed as a network-design problem combining predicted coherence (as a continuous edge weight) with an explicit spanning structure of the acquisition graph.
A coherence-weighted maximum spanning tree augmented with $k$-redundant short-baseline densification (MST + $k$-spanner) outperforms every classical pair-selection method (sequential, $\Delta t$-bounded SBAS, two-tier, Delaunay, dyadic Delaunay, closure-optimal, pure coherence ranking) at small budgets on a semi-synthetic benchmark over a real Sentinel-1 archive ($500$ realizations, $20$--$65$ dates per realization).
On this real-data noise the MST-backbone variants reduce displacement RMSE by $\sim 30$~mm (a $\sim 6\%$ reduction at $f = 0.10$) and spatial-profile RMSE by $\sim 25$~mm (a $\sim 12\%$ reduction) versus the best classical baseline, in both a mountainous and a stable region of the same archive.
On a high-noise parametric synthetic benchmark ($200$ samples, $150$ dates), the Delaunay-backbone variant of the same recipe is the small-budget winner ($\sim 30\%$ lower RMSE than the next-best classical method at $K = 50$--$150$).
The summary statistic used to reduce the per-pixel coherence map to a per-pair scalar is essentially free within the central-tendency family (median, mean, deforming-area variants), so the operationally important choice is the network topology, not the coherence summary.
With coherence prediction solved by available SLC-only random-forest predictors, the binding constraint on SBAS pair selection is connectivity of the date graph; the right algorithm is one that uses predicted coherence as the edge weight of an explicit spanning structure: MST for real-data noise, Delaunay for parametric noise, followed by short-baseline densification.

\section*{Code Availability}
The code used in this study will be made publicly available by the time of publication.

\section*{Conflict of Interest}

Claudia Hulbert is employed by the company Geolabe.

\bibliographystyle{IEEEtran}
\bibliography{references}

@article{Massonnet1998,
  author  = {Massonnet, D. and Feigl, K. L.},
  title   = {Radar interferometry and its application to changes in the {E}arth's surface},
  journal = {Reviews of Geophysics},
  volume  = {36},
  number  = {4},
  pages   = {441--500},
  year    = {1998},
  doi     = {10.1029/97RG03139},
}

@article{Biggs2020,
  author  = {Biggs, J. and Wright, T. J.},
  title   = {How satellite {InSAR} has grown from opportunistic science to routine monitoring over the last decade},
  journal = {Nature Communications},
  volume  = {11},
  pages   = {3863},
  year    = {2020},
  doi     = {10.1038/s41467-020-17587-6},
}

@article{Burgmann2000,
  author  = {B{\"u}rgmann, R. and Rosen, P. A. and Fielding, E. J.},
  title   = {Synthetic aperture radar interferometry to measure {E}arth's surface topography and its deformation},
  journal = {Annual Review of Earth and Planetary Sciences},
  volume  = {28},
  number  = {1},
  pages   = {169--209},
  year    = {2000},
  doi     = {10.1146/annurev.earth.28.1.169},
}

@article{Chen2001,
  author  = {Chen, C. W. and Zebker, H. A.},
  title   = {Two-dimensional phase unwrapping with use of statistical models for cost functions in nonlinear optimization},
  journal = {Journal of the Optical Society of America A},
  volume  = {18},
  number  = {2},
  pages   = {338--351},
  year    = {2001},
  doi     = {10.1364/JOSAA.18.000338},
}

@article{Goldstein1988,
  author  = {Goldstein, R. M. and Zebker, H. A. and Werner, C. L.},
  title   = {Satellite radar interferometry: Two-dimensional phase unwrapping},
  journal = {Radio Science},
  volume  = {23},
  number  = {4},
  pages   = {713--720},
  year    = {1988},
  doi     = {10.1029/RS023i004p00713},
}

@article{Yunjun2019,
  author  = {Yunjun, Z. and Fattahi, H. and Amelung, F.},
  title   = {Small baseline {InSAR} time series analysis: Unwrapping error correction and noise reduction},
  journal = {Computers \& Geosciences},
  volume  = {133},
  pages   = {104331},
  year    = {2019},
  doi     = {10.1016/j.cageo.2019.104331},
}

@article{Berardino2002,
  author  = {Berardino, P. and Fornaro, G. and Lanari, R. and Sansosti, E.},
  title   = {A new algorithm for surface deformation monitoring based on small baseline differential {SAR} interferograms},
  journal = {IEEE Transactions on Geoscience and Remote Sensing},
  volume  = {40},
  number  = {11},
  pages   = {2375--2383},
  year    = {2002},
  doi     = {10.1109/TGRS.2002.803792},
}

@article{Jolivet2012,
  author  = {Jolivet, R. and Lasserre, C. and Doin, M.-P. and Guillaso, S. and Peltzer, G. and Dailu, R. and Sun, J. and Shen, Z.-K. and Xu, X.},
  title   = {Shallow creep on the {H}aiyuan {F}ault ({G}ansu, {C}hina) revealed by {SAR} interferometry},
  journal = {Journal of Geophysical Research: Solid Earth},
  volume  = {117},
  number  = {B6},
  pages   = {B06401},
  year    = {2012},
  doi     = {10.1029/2011JB008732},
}

@article{Biggs2014,
  author  = {Biggs, J. and Ebmeier, S. K. and Aspinall, W. P. and Lu, Z. and Pritchard, M. E. and Sparks, R. S. J. and Mather, T. A.},
  title   = {Global link between deformation and volcanic eruption quantified by satellite imagery},
  journal = {Nature Communications},
  volume  = {5},
  pages   = {3471},
  year    = {2014},
  doi     = {10.1038/ncomms4471},
}

@article{Galloway2011,
  author  = {Galloway, D. L. and Burbey, T. J.},
  title   = {Review: {R}egional land subsidence accompanying groundwater extraction},
  journal = {Hydrogeology Journal},
  volume  = {19},
  number  = {8},
  pages   = {1459--1486},
  year    = {2011},
  doi     = {10.1007/s10040-011-0775-5},
}

@article{Schmidt2003,
  author  = {Schmidt, D. A. and B{\"u}rgmann, R.},
  title   = {Time-dependent land uplift and subsidence in the {S}anta {C}lara valley, {C}alifornia, from a large interferometric synthetic aperture radar data set},
  journal = {Journal of Geophysical Research: Solid Earth},
  volume  = {108},
  number  = {B9},
  pages   = {2416},
  year    = {2003},
  doi     = {10.1029/2002JB002267},
}

@article{Lee2023,
  author  = {Lee, J.-C. and Shirzaei, M.},
  title   = {Novel algorithms for pair and pixel selection and atmospheric error correction in multitemporal {InSAR}},
  journal = {Remote Sensing of Environment},
  volume  = {286},
  pages   = {113447},
  year    = {2023},
  doi     = {10.1016/j.rse.2022.113447},
}

@article{Smittarello2022,
  author  = {Smittarello, D. and d'Oreye, N. and Jaspard, M. and Derauw, D. and Samsonov, S.},
  title   = {Pair selection optimization for {InSAR} time series processing},
  journal = {Journal of Geophysical Research: Solid Earth},
  volume  = {127},
  number  = {3},
  pages   = {e2021JB022825},
  year    = {2022},
  doi     = {10.1029/2021JB022825},
}

@article{Wu2019coh,
  author  = {Wu, H. and Zhang, Y. and Kang, Y. and Lu, Z. and Cheng, X.},
  title   = {Semi-automatic selection of optimum image pairs based on the interferometric coherence for time series {SAR} interferometry},
  journal = {Remote Sensing Letters},
  volume  = {10},
  number  = {11},
  pages   = {1105--1112},
  year    = {2019},
  doi     = {10.1080/2150704X.2019.1650981},
}

@article{Kruskal1956,
  author  = {Kruskal, J. B.},
  title   = {On the shortest spanning subtree of a graph and the traveling salesman problem},
  journal = {Proceedings of the American Mathematical Society},
  volume  = {7},
  number  = {1},
  pages   = {48--50},
  year    = {1956},
  doi     = {10.1090/S0002-9939-1956-0078686-7},
}

@article{Pepe2006,
  author  = {Pepe, A. and Lanari, R.},
  title   = {On the extension of the minimum cost flow algorithm for phase unwrapping of multitemporal differential {SAR} interferograms},
  journal = {IEEE Transactions on Geoscience and Remote Sensing},
  volume  = {44},
  number  = {9},
  pages   = {2374--2383},
  year    = {2006},
  doi     = {10.1109/TGRS.2006.873207},
}

@article{Wang2022coh,
  author  = {Wang, S. and Zhang, G. and Chen, Z. and Cui, H. and Zheng, Y. and Xu, Z. and Li, Q.},
  title   = {Surface deformation extraction from small baseline subset synthetic aperture radar interferometry ({SBAS-InSAR}) using coherence-optimized baseline combinations},
  journal = {GIScience \& Remote Sensing},
  volume  = {59},
  number  = {1},
  pages   = {295--309},
  year    = {2022},
  doi     = {10.1080/15481603.2022.2026639},
}

@article{Zhang2023coh,
  author  = {Zhang, Z. and Li, J. and Duan, P. and Chang, J.},
  title   = {Creep identification by the baseline optimized {TS-InSAR} technique considering the monthly variation in coherence},
  journal = {Geocarto International},
  volume  = {38},
  number  = {1},
  pages   = {2159071},
  year    = {2023},
  doi     = {10.1080/10106049.2022.2159071},
}

@article{Guarnieri1997,
  author  = {Monti Guarnieri, A. and Prati, C.},
  title   = {{SAR} interferometry: A `quick and dirty' coherence estimator for data browsing},
  journal = {IEEE Transactions on Geoscience and Remote Sensing},
  volume  = {35},
  number  = {3},
  pages   = {660--669},
  year    = {1997},
  doi     = {10.1109/36.581984},
}

@article{Zebker1992,
  author  = {Zebker, H. A. and Villasenor, J.},
  title   = {Decorrelation in interferometric radar echoes},
  journal = {IEEE Transactions on Geoscience and Remote Sensing},
  volume  = {30},
  number  = {5},
  pages   = {950--959},
  year    = {1992},
  doi     = {10.1109/36.175330},
}

@article{Perissin2012,
  author  = {Perissin, D. and Wang, T.},
  title   = {Repeat-pass {SAR} interferometry with partially coherent targets},
  journal = {IEEE Transactions on Geoscience and Remote Sensing},
  volume  = {50},
  number  = {1},
  pages   = {271--280},
  year    = {2012},
  doi     = {10.1109/TGRS.2011.2160644},
}

@article{Refice2006,
  author  = {Refice, A. and Bovenga, F. and Nutricato, R.},
  title   = {{MST}-based stepwise connection strategies for multipass radar data, with application to coregistration and equalization},
  journal = {IEEE Transactions on Geoscience and Remote Sensing},
  volume  = {44},
  number  = {8},
  pages   = {2029--2040},
  year    = {2006},
  doi     = {10.1109/TGRS.2006.872907},
}

@article{Youm2020,
  author  = {Youm, M. and Kim, J. and Park, S. and Lee, T. and Jeong, M.-H.},
  title   = {Optimal minimum spanning tree algorithm for improving coherence of persistence scatter-interferometric synthetic aperture radar technique},
  journal = {Sensors and Materials},
  volume  = {32},
  number  = {12},
  pages   = {4429--4439},
  year    = {2020},
  doi     = {10.18494/SAM.2020.3082},
}

@article{Pepe2015,
  author  = {Pepe, A. and Yang, Y. and Manzo, M. and Lanari, R.},
  title   = {Improved {EMCF-SBAS} processing chain based on advanced techniques for the noise-filtering and selection of small baseline multi-look {DInSAR} interferograms},
  journal = {IEEE Transactions on Geoscience and Remote Sensing},
  volume  = {53},
  number  = {8},
  pages   = {4394--4417},
  year    = {2015},
  doi     = {10.1109/TGRS.2015.2396875},
}

@article{Duan2020,
  author  = {Duan, M. and Xu, B. and Li, Z.-W. and Wu, W.-H. and Wei, J.-C. and Cao, Y.-M. and Liu, J.-H.},
  title   = {Adaptively selecting interferograms for {SBAS-InSAR} based on graph theory and turbulence atmosphere},
  journal = {IEEE Access},
  volume  = {8},
  pages   = {112898--112909},
  year    = {2020},
  doi     = {10.1109/ACCESS.2020.3002990},
}

@article{Wang2025,
  author  = {Wang, X. and Du, Q. and Luo, Y. and Mao, W. and Liu, G.},
  title   = {Optimized {SAR} interferogram selection by modeling {SAR} coherence with the combined analysis of {NDVI} and spatiotemporal baseline},
  journal = {IEEE Geoscience and Remote Sensing Letters},
  volume  = {22},
  pages   = {1--5},
  year    = {2025},
  doi     = {10.1109/LGRS.2025.3528759},
}

@article{Rocca2007,
  author  = {Rocca, F.},
  title   = {Modeling interferogram stacks},
  journal = {IEEE Transactions on Geoscience and Remote Sensing},
  volume  = {45},
  number  = {10},
  pages   = {3289--3299},
  year    = {2007},
  doi     = {10.1109/TGRS.2007.902286},
}

@article{Morishita2015,
  author  = {Morishita, Y. and Hanssen, R. F.},
  title   = {Temporal decorrelation in {L}-, {C}-, and {X}-band satellite radar interferometry for pasture on drained peat soils},
  journal = {IEEE Transactions on Geoscience and Remote Sensing},
  volume  = {53},
  number  = {2},
  pages   = {1096--1104},
  year    = {2015},
  doi     = {10.1109/TGRS.2014.2333814},
}

@article{Ansari2021,
  author  = {Ansari, H. and De Zan, F. and Parizzi, A.},
  title   = {Study of systematic bias in measuring surface deformation with {SAR} interferometry},
  journal = {IEEE Transactions on Geoscience and Remote Sensing},
  volume  = {59},
  number  = {2},
  pages   = {1285--1301},
  year    = {2021},
  doi     = {10.1109/TGRS.2020.3003421},
}

@article{Maghsoudi2022,
  author  = {Maghsoudi, Y. and Hooper, A. J. and Wright, T. J. and Lazecky, M. and Ansari, H.},
  title   = {Characterizing and correcting phase biases in short-term, multilooked interferograms},
  journal = {Remote Sensing of Environment},
  volume  = {275},
  pages   = {113022},
  year    = {2022},
  doi     = {10.1016/j.rse.2022.113022},
}

@article{Zheng2022,
  author  = {Zheng, Y. and Fattahi, H. and Agram, P. and Simons, M. and Rosen, P.},
  title   = {On closure phase and systematic bias in multilooked {SAR} interferometry},
  journal = {IEEE Transactions on Geoscience and Remote Sensing},
  volume  = {60},
  pages   = {5226611},
  year    = {2022},
  doi     = {10.1109/TGRS.2022.3167648},
}

@article{DeZan2015,
  author  = {De Zan, F. and Zonno, M. and L{\'o}pez-Dekker, P.},
  title   = {Phase inconsistencies and multiple scattering in {SAR} interferometry},
  journal = {IEEE Transactions on Geoscience and Remote Sensing},
  volume  = {53},
  number  = {12},
  pages   = {6608--6616},
  year    = {2015},
  doi     = {10.1109/TGRS.2015.2444431},
}

@article{Mirzaee2023,
  author  = {Mirzaee, S. and Amelung, F. and Fattahi, H.},
  title   = {Non-linear phase linking using joined distributed and persistent scatterers},
  journal = {Computers \& Geosciences},
  volume  = {171},
  pages   = {105291},
  year    = {2023},
  doi     = {10.1016/j.cageo.2022.105291},
}


\end{document}